\documentclass[a4paper,12pt]{aastex631}

\def\degr{\ensuremath{^\circ}}
\def\degrC{\ensuremath{^\circ\!\mathrm{C}}}

\makeatletter
\renewenvironment{thebibliography}[1]{%
    \section*{\refname}%
    \@mkboth{\MakeUppercase\refname}{\MakeUppercase\refname}%
    \list{\@biblabel{\@arabic\c@enumiv}}%
    {\settowidth\labelwidth{\@biblabel{#1}}%
        \leftmargin\labelwidth
        \advance\leftmargin\labelsep
        \usecounter{enumiv}%
        \let\p@enumiv\@empty
        \renewcommand\theenumiv{\@arabic\c@enumiv}}%
    \sloppy
    \clubpenalty4000
    \@clubpenalty \clubpenalty
    \widowpenalty4000%
    \sfcode`\.\@m}
    {\def\@noitemerr
    {\@latex@warning{Empty `thebibliography' environment}}%
    \endlist}

\def\@rmpt#1.{#1}
\def\put@pt#1#2.#3{\ifx#3\empty\@rmpt#2#1\else #2.\kern-.25em\relax#1\@rmpt#3\fi} 
\def\Mag#1{\ensuremath{\put@pt{^m}#1.\empty}} 
\def\hour#1{\ensuremath{\put@pt{^h}#1.\empty}} 
\def\arcdeg#1{\ensuremath{\put@pt{^\circ}#1.\empty}} 
\def\arcmin#1{\ensuremath{\put@pt{'}#1.\empty}} 
\def\arcsec#1{\ensuremath{\put@pt{''}#1.\empty}} 
\makeatother

\begin{document}
\title{Automation of the ``Astro-M'' complex telescopes}
\author{Emelianov E.V.}
\author{Fatkhullin T.A.}
\affiliation{Special Astrophysical Observatory of the Russian Academy of Sciences (SAO RAS),
    Nizhny~Arkhyz, 369167~Russia}
\journalinfo{All-Russian Scientific Conference ``Ground-Based Astronomy: Across the Century''
    dedicated to the 60th anniversary of the SAO RAS (October 5 — 9, 2026) }

\begin{abstract}
This paper describes the experience of developing an automation system for the ``Astro-M" telescope
complex at the Special Astrophysical Observatory of the Russian Academy of Sciences (SAO RAS).
Development of the complex began in 2017, and by 2020, observations in semi-automatic mode had
commenced on two of the telescopes.

The paper discusses the key hardware and software developments that enable the automation of five
telescopes, each featuring a primary mirror with a diameter of 0.5 metres. The results of
development work for the first two telescopes, equipped with ``10Micron'' mounts, are described,
along with preparations for automating the remaining three, which use ``Astrosib'' mounts.

The developments include groundwork for an observation scheduler which, by utilising data from
various sensors (such as meteorological instruments, IR bolometers, etc.), will ultimately enable
the entire system to be fully automated.
\end{abstract}


\section*{Introduction}
Since 2017, construction and commissioning of the complex of small telescopes ``Astro-M'' has been
under way at the SAO RAS. The primary scientific purpose of the complex is undertaking of search tasks
involving long-term photometric monitoring, as well as studies of selected objects. Observations from the first
two telescopes of the complex have already resulted in a number of scientific publications, including the
detection of exoplanet candidates and variable stars, as well as the photometric monitoring of blazars.

Today the complex consists of five 0.5-metre Ritchey--Chr\'etien telescopes ``Astrosib RC-500'' (F/2.7 at
prime focus or F/8 at Cassegrain focus). Two telescopes are installed on German-type mounts ``10Micron
GM4000HPS'', three on the fork mount ``Astrosib FM-700''. One telescope is located in a ``Baader All-sky
Dome~4.5'' dome, the rest in ``Astrosib ASD-4.5'' domes. Since spring~2020, regular observations
commenced on the first telescope (a prime-focus photometer based on a turret and a CCD manufactured by
``Finger Lakes Instrumentation'' with a Johnson--Cousins filter set), and since January 2021 also on the
second one (mainly on a Cassegrain-focus photometer based on an FLI turret and an Andor EM-CCD,
Johnson--Cousins system).

\section{Architecture of the automation system}
\subsection{General interaction scheme}
The system is built on a distributed principle that best reflects UNIX-way traditions. Each telescope has its
own control computer based on Calculate Linux. Power to the computer and astronomical equipment (mount,
telescope, dome, etc.) is supplied from a local uninterruptible power supply (UPS) included
in the dome control kit. Interaction between components of one observation site is carried out through local
TCP sockets, which, if necessary, can be wrapped in SSH tunnels. Emergency power-off of equipment from
the UPS is performed by a contactor controlled from a common centre.

Initially, the heterogeneous structure of the presented equipment didn't imply not only uniform centralisation,
but even elementary automation of the equipment, since the necessary software was completely absent. At
the first stage of development, to provide ``manual'' start of observations but automatic control and stopping
of them, a number of low-level services were developed with local connection via TCP or UNIX
sockets\footnote{\url{https://github.com/eddyem/small_tel}}.

\begin{itemize}
\item \textbf{Dome daemon} allows organising a local (on each control computer to its own
    equipment) connection with functions for control and monitoring of the dome state. The
    daemon has a direct connection to the weather service, and in case of danger
    (precipitation, thunderstorm, high humidity, strong wind, power outage) performs emergency
    closing of the shutters. Daemons of different domes have a common protocol, which makes
    work with them uniform.
\item \textbf{Telescope daemon} controls telescope units: shutters, focuser, heating of
    the secondary mirror and ventilation of the primary mirror.
\item \textbf{Mount daemon} (at this stage only for 10Micron mounts) allows setting object
    coordinates, changing state (slewing, tracking, stop, etc.) and performing pointing to
    objects via the virtual planetarium Stellarium. In the previous version only control via
    the Stellarium protocol was performed, which required the additional utility
    \texttt{send\_coords}. In the upgraded version, direct control via a TCP-socket is also possible.
\item \textbf{Weather daemon} connects to the unified weather service centre, and locally
    creates a FITS header with current weather parameters, and also allows the above-mentioned
    daemons to obtain quick access to weather data via shared memory (for refraction correction, emergency
    termination of observations etc.).
\item \textbf{ccd\_capture} -- a utility that allows uniform work with different types of
    light detectors, focusing devices and filter turrets. The utility can be launched
    standalone or operate as a client-server application. When forming a FITS file, the
    utility can add specified files to the header (for example, those formed by the
    above-mentioned daemons).
\end{itemize}

Following precise alignment of the 10Micron mount axes and annual updates to the pointing
correction system (PCS) data, maximum exposure times without additional guiding reach
5--10~minutes (with stellar image distortion not exceeding~$\arcsec{0.5}$).

\subsection{Organisation of observations}
At this stage of development, due to the absence of a central scheduler, observations are
started by a human using the corresponding utilities and bash scripts.

The start of observations is performed using a bash script that:
\begin{itemize}
    \item turns on power to the mount, telescope and attached equipment using a USB-controlled
    relay;
    \item commands the dome to open;
    \item turns on the mount controller (for 10Micron this is done separately a few seconds
    after power is supplied);
    \item sets the operating temperature of the FLI CCD detector (from $-40\degrC$ to
    $-30\degrC$ depending on the season);
    \item after the dome has finished opening, commands the telescope shutters to open.
\end{itemize}

Then the main bash script is launched, which is the heart of the current automation system.
It implements an infinite observation loop that is interrupted only when terminal conditions
occur. Let us consider its key blocks.
\begin{enumerate}
\item Protection against multiple launches (in case the user carelessly starts another
    process).
\item\label{cyclestart} Check of the time remaining until the end of the night (a simple
    utility is called that computes the time when the Sun rises above a specified level above
    the horizon). If completion is detected, transition to step~\ref{cycleend} is performed.
\item Check of the dome state (since the dome may be automatically closed in bad weather)
    and monitoring of weather conditions. If the conditions do not allow continuing
    observations, transition to step~\ref{cycleend} is performed.
\item Check of forced (manual) stop flags. These flags are files created by user in
    the working directory: \texttt{stopobs} (stop observations and go to
    step~\ref{cycleend}) or \texttt{exitjob} (abort execution of the script so that the user
    can perform the required actions manually: for example, close the dome, stop the mount and
    wait for improvement of weather conditions). In the future, it is planned to add an
    automatic pause in operation based on weather parameter monitoring.
\item Check of the time until mount flip and the mount state. The 10Micron mount
    performs a stop when the motion limit in a given hemisphere is reached. To prevent
    interruptions in observations, no less than two or three exposures before the end of
    motion, the telescope is re-pointed and it goes into the opposite hemisphere via a flip.
\item Focusing. On the first run, telescope focusing is performed immediately. First,
    using an approximated dependence of the focuser position on ambient temperature, the
    average position is computed. Then images are accumulated in the interval $\pm0.3\,$mm
    from this position with a step of $0.1\,$mm, after which, by robust fitting of a parabola
    to the FWHM--focus dependence, the exact focus position is computed, a command to change
    the focuser position is issued, and after its completion transition to the next step is
    performed.\par
    During observations, refocusing is performed every 2--3~hours.
\item Taking science frames. Considering that the FLI detector used is subject to
    so-called ``ghosts'' from previous frames, before taking a frame with the required
    exposure, short illumination with IR LEDs is performed (with the shutter closed), then a
    series of fast reads. If photometry is not performed in white light, before each frame a
    filter change and focus correction for the given filter are performed.
    Transition to step~\ref{cyclestart}.
\item\label{cycleend} End of observations: closing the dome, parking the telescope, taking
    calibration frames, launching the final bash script (closing telescope doors and powering off). Archiving
    data to network storage.
\end{enumerate}

\section{Auxiliary services}
\subsection{Weather monitoring}
In the process of developing the system, a
``superweatherdaemon''\footnote{\url{https://github.com/eddyem/small_tel/tree/master/Daemons/weatherdaemon_multimeteo}}
was created, supporting operation with many weather stations simultaneously. Its main functions:
\begin{itemize}
    \item Collection of current data from multiple sources:
    \begin{itemize}
        \item ultrasonic weather station WXA100-06~-- the main source of meteorological data;
        \item Reinhard weather station with a mechanical anemometer~-- cloudiness data (in a
        narrow spot with a diameter of $15\degr$);
        \item optical rain sensor Hydreon RG-11~-- data on the presence and intensity of
        precipitation;
        \item lightning sensor developed on the basis of two AS3935
        sensors\footnote{\url{https://github.com/eddyem/stm32samples/tree/master/F1:F103/AS3935-lightning}};
        \item backup network connection to the BTA control system for obtaining weather data
        in case of problems with the main weather station;
        \item UPS in the server rack for warning issuing about a power outage of the complex.
    \end{itemize}
    \item Collection of data into a unified structure taking into account the priorities of
    weather stations and their sensors. ``Raw'' data from each source are logged into a
    separate file by a service running on the main server of the complex.
    \item Aggregation and statistical processing: determination of the maximum wind speed per
    hour and per day, priority (with weight equal to the first and second power of wind speed)
    wind direction over five and sixty minutes. Determination of the weather danger level based
    on the obtained data. In case of emergency situations (thunderstorm closer than 5\,km or
    power outage), the client is also issued a special flag \texttt{ForceOFF=1}.
    \item Integration with the decision-making system~-- on each node computer a service is
    running that creates a file with current weather data in FITS header format, and also
    allows dome daemons, etc. to obtain it via shared memory. The local utility
    \texttt{chkweather} allows to check the current weather data in the terminal.
\end{itemize}

\subsection{Power management}
Besides the USB relay block connected to each node computer for controlling the power of
astrophysical equipment, Modbus relays are installed in the dome motor controller blocks,
controlled by the central weather server of the complex via fibre-optic RS-485 converters.

Since emergency power-off requires control of preliminary dome closing, telescope parking and
equipment shutdown, at this stage of implementation (without a common scheduler for all
telescopes) this option is not automated. Using the developed utility \texttt{modbus\_relay},
one can manually control the power of the dome UPS load connected via a contactor.

Dome UPSes are inverter units with backup power from high-capacity car batteries. The battery
capacity is sufficient to close the dome, park the telescope and maintain the control computer
operational for at least two hours. During planned power outages, the control computers are
shut down in advance, and then the load power is also turned off from the weather server
(while the Modbus relay itself and the network subsystem remain energised).

Similarly~--- using Modbus relays and contactors~--- the power of the server rack load of the
complex is controlled. During a power outage, only the weather server with the main router
remain connected to the rack UPS. The possibility of centralised shutdown of input power is
also provided. This will allow, in case of danger of an approaching thunderstorm, automatically
turning off almost all equipment (except for the minimal subsystems necessary for communication
with the ``outside world'' and weather monitoring), and after the threat has passed, turning
it on.

\section{Other developments}
\subsection{Universal tool for working with light detectors}
The utility \texttt{ccd\_capture}\footnote{\url{https://github.com/eddyem/CCD_Capture}} is an
evolutionary development of the earlier program \texttt{fli\_control}. The main idea is to
create a unified interface for controlling CCD and CMOS cameras from different manufacturers,
as well as additional equipment: focusing devices and filter turrets.

The utility is built on an object-oriented principle (as far as the C language allows implementing
object-oriented programming). For each camera model, a separate module is implemented as a shared
library. At present, devices from Apogee, Basler, FLI, Grashopper, Hikrobot, Toupcam and ZWO are
supported. Also, for testing purposes, modules ``artificial star'' and ``crawling raster'' are implemented.

Operating modes:
\begin{itemize}
    \item Standalone application for local work. It allows controlling devices, obtaining and
    saving FITS images, or viewing them in real time using OpenGL.
    \item Client--server. It allows remote control of devices and
    real-time viewing of the obtained images. This mode is also convenient when the client and
    server are located on the same computer, since it allows not disconnecting from the device
    (some CCDs stop maintaining the set temperature if disconnected), while allowing a remote
    user to view the current images.
\end{itemize}

Advantages:
\begin{itemize}
    \item Unified command-line interface for all types of cameras.
    \item Easy extensibility: adding support for a new device requires only writing the
    corresponding module.
    \item Unified codebase: fixes and improvements are automatically applied to all supported
    devices.
\end{itemize}

\subsection{IR all-sky camera for cloudiness analysis}
Based on five MLX90640 IR bolometers ($32\times24\,$pixels), an all-sky camera was developed
for automatic cloud
monitoring\footnote{\url{https://github.com/eddyem/stm32samples/tree/master/F3:F303/MLX90640-allsky}}.

The camera elements (except for the BME280 module located under the outer ``skirt'') are
placed in a sealed housing having a condensate drain channel. The housing lid temperature is
measured by four thermistors: together with the readings of the BME280 sensor (temperature,
humidity, atmospheric pressure) and two power MOSFETs (whose heat-sink is the housing lid),
they allow automatically preventing moisture accumulation on the sensors or their icing.

The sensor power supply is equipped with lightning protection, after which galvanically
isolated DC-DC converters from 12\,V are installed. Data transmission to the weather server is
implemented via a fibre-optic RS-232 ``extender'', allowing data transmission over a distance
of up to 100\,m.

At present, the camera is in trial operation: it is necessary to accumulate material for
``stitching'' data from five sensors into a single image, qualitative and quantitative
determination of cloudiness, and integration of the obtained data into the unified weather
service.

\subsection{Axis encoder controller}
Three telescopes of the complex are equipped with fork-type ``Astrosib VM-700'' mounts that lack an
integrated intelligent control system. During the development of such a system, it
turned out that the mount drive controller Sidereal Servo does not allow obtaining the current
axis speeds, and reads axis encoder data at a frequency of 20\,Hz, which is clearly
insufficient to compute precise speeds for motion correction at least 10~times per second.

To significantly increase the encoder polling frequency by the control system, a
controller\footnote{\url{https://github.com/eddyem/stm32samples/tree/master/F1:F103/BISS_C_encoders}}
was developed that allows:
\begin{itemize}
    \item reading encoder data and converting it into text format both on request and at
    a specified interval;
    \item transmitting readings to the computer via USB, and also changing the device
    configuration via a simple text protocol;
    \item sending the read data to the Sidereal Servo controller at a specified interval (at
    present this option is not used, since it turned out that during operation the mentioned
    controller does not use axis encoder data).
\end{itemize}

The implementation of the controller made it possible to proceed to the development of a control
system for fork mounts.

\subsection{Development of a control system for fork mounts}
The control system for ``Astrosib VM-700'' fork mounts is built on a two-level principle. The
lower level provides direct interaction with the drive controller and primary data processing;
the upper level implements the logic of pointing, tracking and correction. Both levels are
designed for integration into the general distributed architecture of the complex.

The lower level is a software layer for working with the ``Sidereal Servo II'' controller via
a serial interface. It hides the low-level details of the protocol and provides a unified API
to higher-level modules. Main capabilities:
\begin{itemize}
    \item \textbf{Motor control and telemetry}: sending positioning and speed commands, reading
    currents, temperatures, voltages and current axis positions.
    \item \textbf{Axis encoder data processing}: interaction with the encoder controller described
    above. To obtain smoothed position and speed values at a frequency of up to
    1~kHz, a Kalman filter and a moving average filter (over the last 50~samples) are used.
    This allows computing instantaneous speeds with accuracy sufficient for operation of a PID
    controller.
    \item \textbf{Speed PID-controller}: the built-in proportional-integral-derivative
    controller ensures speed stabilisation during object tracking.
    \item \textbf{Test signal generation}: support for linear speed changes (trapezoidal ramp)
    and other patterns for calibration and debugging of the system.
\end{itemize}

The upper level is the main executive module implementing all the logic of controlling the
fork mount as part of the automated system. Its architecture includes the following key
components:
\begin{itemize}
    \item \textbf{Mount class \texttt{Asibfm700Mount}}~-- the core of the program, inherited
    from the standardised interface \texttt{MccGenericMount} of the \texttt{mcc} library. It is
    responsible for initialisation, execution of pointing and tracking commands,
    as well as checking entry into blocking zones (PZone) to prevent collisions with the mount
    column and other elements.
    \item \textbf{Servo controller class \texttt{Asibfm700ServoController}}~-- a wrapper over
    the lower level, managing the hardware state of the mount. It encapsulates serial port
    settings, PID controller parameters, methods for setting modes (stop, slew, track) and
    error handling with timeouts.
    \item \textbf{Network server \texttt{asibfm700\_netserver}} provides remote control via TCP
    sockets. It supports text commands (for example, \texttt{RELOADCFG} for reloading the
    configuration), which allows integrating the program into the general automation system,
    where commands can come from the central scheduler.
    \item \textbf{Pointing correction model module \texttt{asibfm700\_pcm\_fit}} implements the
    construction and application of a combined (classical and polynomial) Pointing Correction
    Model (PCM). Using the model, corrections to the pointing coordinates are computed,
    compensating for instrumental errors (manufacturing inaccuracy, flexures). This allows
    achieving pointing accuracy sufficient for working with the field of view of CCD cameras.
    Systematic residuals not compensated by the classical model are approximated by polynomial
    splines.
\end{itemize}

The block also includes a set of auxiliary utilities for configuring mount parameters, calibrating
encoders and testing the PID controller. All lower-level code is written in C11, and the upper
level in C\texttt{++}23 (both using CMake), and is fully integrated into the ecosystem of the
``Astro-M'' complex.

Currently, the fork mount control system is undergoing trial operation on one of the
complex's telescopes. Initial studies of pointing and tracking accuracy, conducted following
careful tuning of the software-based PID controller, demonstrate tracking precision
of~$\arcsec{0.4}$ or better (as measured by the axial encoders). This implies that the maximum
exposure times for fork-mounted systems are limited solely by alignment precision and mechanical
flexure. Exposure durations of at least 10~minutes are expected, with image distortion remaining at
or below~$\arcsec{0.5}$.

\section*{Conclusion}
The work performed has made it possible to create the foundation of a full-fledged automation system
for the telescopes of the ``Astro-M'' complex. Two telescopes on 10Micron GM4000HPS mounts operate
in the mode of regular observations: the first is used to search for variable stars and exoplanet
transits, the second is used for photometric studies.

The system includes the necessary components for transition to the next stage of development.
\begin{itemize}
    \item Utilities for controlling the observation cycle with functions of focusing,
    re-pointing and monitoring of meteorological parameters.
    \item A distributed architecture with services for controlling domes, telescope nodes,
    mounts and attached equipment.
    \item An emergency power shutdown control system for the complex.
\end{itemize}

The nearest development prospects are related to full robotisation of all five telescopes of
the complex. Key directions:
\begin{itemize}
    \item development of a unified observation scheduler distributing tasks between telescopes
    taking into account weather conditions and scientific priorities (including immediate
    response to alert events);
    \item standardisation of communication protocols between system nodes;
    \item creation of a secure web interface for remote control and monitoring capabilities;
    \item refinement of the cloudiness monitoring system for more reliable automatic
    decision-making.
\end{itemize}

Adding cloudiness monitoring and developing a general scheduler will become the final stage of
creating a fully automated complex capable of observations undertaking in autonomous mode
without human participation. This will allow to sufficiently increase the volume of scientific
data obtained at the ``Astro-M'' complex and will bring it closer to the status of a
full-fledged robotic observatory.

Publications based on observations from the first two telescopes of the complex are listed in the
bibliography.

\begin{acknowledgements}
Observations with the SAO RAS telescopes are supported by the Ministry of Science and Higher
Education of the Russian Federation. The complex ``Astro-M'' was built with support of Russian
Science Foundation grant 14-50-00043. Telescopes~4 and~5 were purchased as part of the ``Science and
Universities'' program for upgrading instrumentation.
\end{acknowledgements}

\end{document}